\documentclass[12pt,a4paper]{article}
\usepackage[T1]{fontenc}
\usepackage[utf8]{inputenc}
\usepackage[hmargin=0.92in,vmargin=1in]{geometry}
\usepackage{amsmath,amssymb}
\usepackage{newtxtext,newtxmath}
\usepackage{graphicx}
\usepackage{braket,placeins}
\usepackage{microtype}
\usepackage{setspace}
\usepackage{caption}
\usepackage{cite}
\usepackage[hidelinks]{hyperref}
\makeatletter
\renewcommand\section{\@startsection{section}{1}{\z@}{-2.6ex plus -0.5ex minus -.2ex}{1.1ex plus .2ex}{\normalfont\normalsize\bfseries}}
\renewcommand\subsection{\@startsection{subsection}{2}{\z@}{-2ex plus -.5ex minus -.2ex}{.8ex plus .2ex}{\normalfont\normalsize\bfseries}}
\makeatother
\begin{document}
\pagestyle{plain}

\begin{center}{\large\bfseries
Spectral Filtering of Triplet Correlations in Rashba Superconducting Quantum Dots
\par}\end{center}

\begin{center}\small\textbf{
Alfonso Maiellaro\textsuperscript{1,2$\star$},
Francesco Romeo\textsuperscript{2,3},
Claudio Guarcello\textsuperscript{2,3},
Mattia Trama\textsuperscript{2,3} and
Roberta Citro\textsuperscript{2,3}
}\end{center}

\begin{center}
\footnotesize\itshape
{\bf 1} CNR-SPIN, c/o Universit\`a di Salerno, 84084 Fisciano (SA), Italy
\\
{\bf 2} Dipartimento di Fisica ``E.R. Caianiello'', Universit\`a di Salerno, Via Giovanni Paolo II 132, 84084 Fisciano (SA), Italy
\\
{\bf 3} INFN, Sezione di Napoli, Gruppo collegato di Salerno, Italy
\\[\baselineskip]
$\star$ \href{mailto:alfonso.maiellaro@spin.cnr.it}{\small alfonso.maiellaro@spin.cnr.it}
\end{center}

\section*{Abstract}
\textbf{\boldmath{%
Spin-triplet superconductivity is a key resource for spintronics and quantum technologies, yet its electrical fingerprint remains elusive because induced triplet correlations coexist with conventional singlet pairing. Here we show that quantum confinement enables an energy-selective filter for induced triplet correlations in a Rashba superconducting quantum dot. Rashba-split confined states generate closely spaced resonances that selectively enhance equal-spin Andreev reflection, producing a characteristic doublet in the charge current. These spectral regions also exhibit sizable nonlocal triplet correlations and a superconductivity-enhanced Edelstein response. Our results establish quantum confinement as a resource for energy-selective triplet superconductivity and charge spectroscopy as an accessible transport marker at zero magnetic field.
}}

\section{Introduction}
Spin-triplet superconducting correlations are fundamental to superconducting spintronics~\cite{Jeon2023,PhysRevLett.111.226801,PhysRevB.106.054513,Yi,PhysRevB.110.104514} and several proposals for topological quantum devices~\cite{PhysRevB.107.064505,PhysRevB.106.155407,Linder2015,Eschrig2015,RevModPhys.91.045005}.
Harnessing these correlations requires identifying the states through
which they become accessible to electrical transport. Related triplet-transport mechanisms have also been
investigated in magnetic Josephson junctions
~\cite{PhysRevLett.111.226801,PhysRevB.106.054513}
and $p$-wave magnetic superconductors~\cite{Yi}. Rashba spin-orbit coupling (SOC) permits singlet and triplet pair
correlations to coexist even when the imposed pairing is purely spin
singlet~\cite{Edelstein2003,PhysRevB.92.134512,PhysRevB.94.125415}, providing a route to superconducting spin
functionality without magnetic fields or ferromagnetic elements.
Their electrical identification remains challenging because normal
Rashba conductors already exhibit spin-dependent transport and
charge-to-spin conversion~\cite{RojasSanchez2013,Lesne2016,
nanolett.9b04079,PhysRevLett.116.166102,RevModPhys.87.1213,PhysRevB.94.104419,PhysRevB.95.205424,EDELSTEIN1990233,Johansson_2024,SciPostPhysBallistic,Maiellaro2025}.
A useful spectroscopic approach must therefore connect experimentally
accessible transport features to the microscopic superconducting
correlations.

Quantum confinement offers a mechanism for establishing this connection
through spectral selection.
A gate tunes discrete confined states~\cite{PhysRevB.59.3831} through the transport window, while Rashba SOC reorganizes their spin and orbital character~\cite{PhysRevB.78.024518,PhysRevB.77.045311,Rodero01122011}.
In particular, SOC can split orbitally degenerate multiplets into
nearby Kramers doublets while preserving time-reversal symmetry.
This spectral structure provides a means of selecting resonances with
enhanced equal-spin Andreev conversion and resolving their contribution
to transport.
Oxide interfaces such as LaAlO$_3$/SrTiO$_3$ provide a relevant platform,
combining superconductivity, electrically tunable Rashba SOC, and
electrostatic confinement within the same two-dimensional electron
system~\cite{science.1146006,caviglia2010,GUARCELLO2024115596,SciPostPhys,SciPostPhysBallistic}.

Here we show that a superconducting Rashba quantum dot coupled to two
normal-metal reservoirs exhibits enhanced
equal-spin Andreev reflection over specific ranges of chemical potential associated with nearby Rashba-split Kramers doublets.
In the regime studied, these spectral regions coincide with extended nonlocal triplet correlations, a characteristic doublet in the charge current, and a pronounced superconducting Edelstein spin response.
By relating the confined spectrum to spin-resolved scattering and
real-space pair amplitudes, we identify the microscopic origin of this
transport selectivity.
Our results establish confinement as a resource for electrically
selecting triplet-active resonances at zero magnetic field and identify
charge spectroscopy as an accessible marker of these windows in
time-reversal-symmetric superconducting devices.

\section{Model and transport formalism}
\label{sec:model}
\begin{figure}[htbp]
    \centering
    \includegraphics[width=0.96\textwidth]{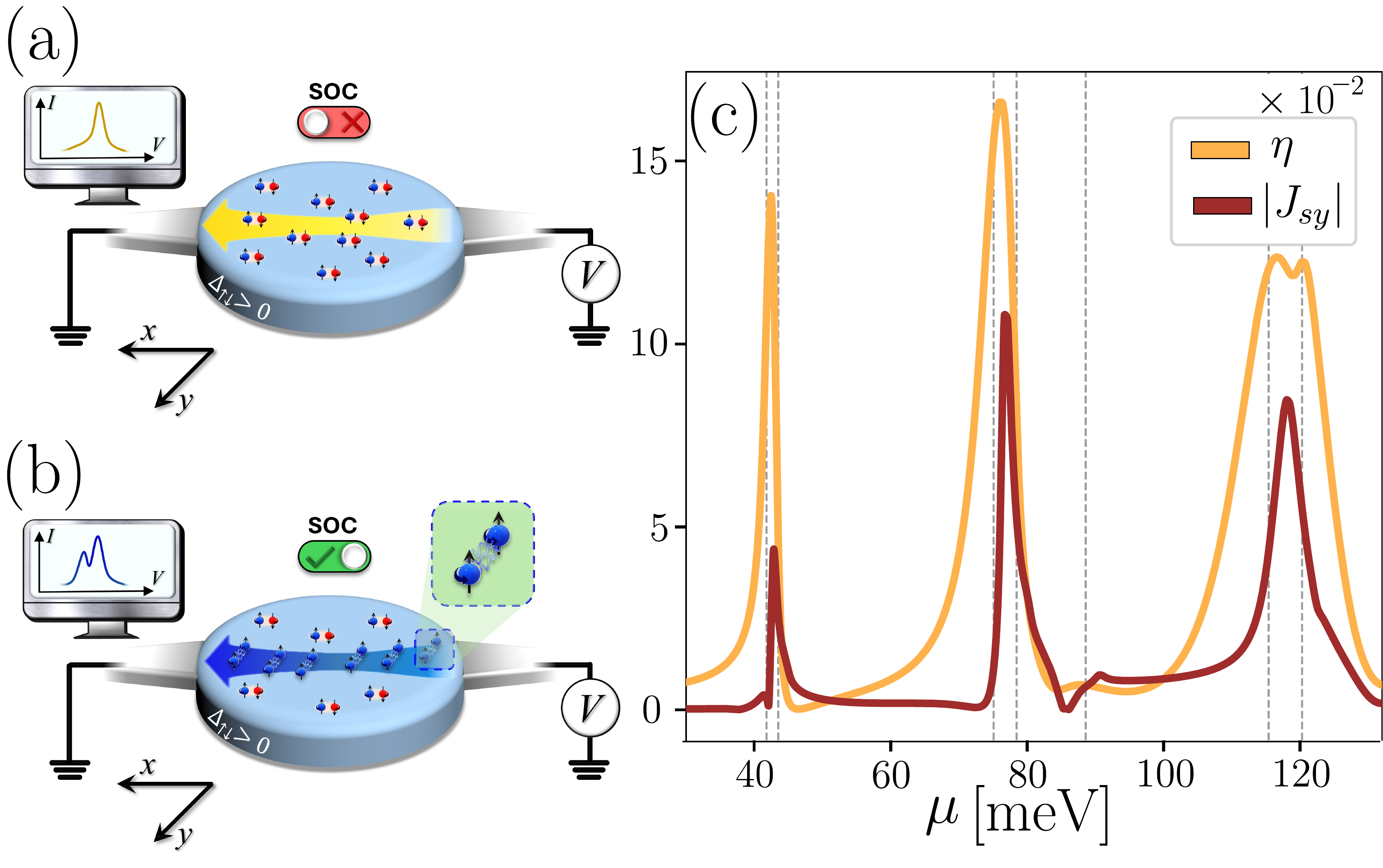}
    \caption{Schematic representation of a voltage-biased quantum dot modeled as a superconducting interface (blue region) coupled to two normal reservoirs (gray regions) without (a) and with (b) spin-orbit coupling. 
    (c) Spin current $|J_s^y|$ and anomalous Andreev reflection efficiency $\eta$ as functions of chemical potential $\mu$.}
    \label{Fig1}
\end{figure}

We consider the two-terminal geometry sketched in Fig.~\ref{Fig1}. A circular superconducting quantum dot is connected to two normal-metal reservoirs, which provide the asymptotic incoming and outgoing quasiparticle states. The dot constitutes the superconducting scattering region, whereas the pairing potential vanishes inside the leads. Its normal-state Hamiltonian is discretized on a square lattice and includes kinetic energy and Rashba SOC,

\begin{equation}
H=H_0+H_{\mathrm{SO}},
\label{eq:Hnormal}
\end{equation}
with
\begin{align}
H_0 &=
\sum_{i,j}
\Big\{
(-\mu+2t_x+2t_y)\Psi_{i,j}^\dagger\sigma_0\Psi_{i,j}
-\big[
\Psi_{i,j}^\dagger\sigma_0
(t_x\Psi_{i+1,j}+t_y\Psi_{i,j+1})
+\mathrm{H.c.}
\big]
\Big\},
\label{eq:H0}\\[4pt]
H_{\mathrm{SO}} &=
i\alpha\sum_{i,j}
\Psi_{i,j}^\dagger
\big(
\sigma_y\Psi_{i+1,j}
-\sigma_x\Psi_{i,j+1}
\big)
+\mathrm{H.c.}
\label{eq:HSO}
\end{align}
Here $\Psi_{i,j}=(c_{i,j,\uparrow},c_{i,j,\downarrow})^T$, $\sigma_0$ is the identity matrix, and $\boldsymbol{\sigma}=(\sigma_x,\sigma_y,\sigma_z)$. The parameters $\mu$ and $\alpha$ denote the dot chemical
potential and the Rashba coupling, respectively. All the discussed results are obtained for zero magnetic field, so that time-reversal symmetry and Kramers degeneracy are preserved.
Superconductivity is introduced inside the quantum dot through the local spin-singlet pairing Hamiltonian
\begin{equation}
H_P=
\sum_{i,j}
\left(
\Delta
c_{i,j,\uparrow}^{\dagger}
c_{i,j,\downarrow}^{\dagger}
+\mathrm{H.c.}
\right),
\label{eq:pairing}
\end{equation}
where $\Delta$ is the superconducting order parameter. To connect the model to oxide-interface devices, we use parameters appropriate for the low-energy $xy$-like band of the LAO/STO $(001)$ interface~\cite{PhysRevB.107.L201405,Maiellaro2025,SciPostPhysBallistic}. For an effective mass $m_{\mathrm{eff}}=0.8m_e$ and lattice spacing $a=0.39$~nm, the tight-binding hopping parameters are $t_x=t_y\simeq313$~meV and the Rashba hopping is $\alpha=12$~meV. We take a dot radius $r/a=10$ and set $\Delta=0.5$~meV, chosen as an effective proximity-induced energy scale. The chemical potential is varied across the discrete resonances of the confined system. The coupling between the normal leads and the quantum 
dot is described by the same hopping amplitude used within the dot.\\
Transport is evaluated within a Bogoliubov--de Gennes (BdG) scattering-matrix approach~\cite{PhysRevB.84.024531}. The scattering states in the normal leads are represented in the electron-hole (Nambu) basis, and the matrix $S_{mm'}^{\alpha\beta,jj'}$ connects an incoming quasiparticle of type $\beta=e,h$ in lead $j'$ and transverse channel $m'$ to an outgoing quasiparticle of type $\alpha=e,h$ in lead $j$ and channel $m$. Within linear response, at zero temperature, the charge and spin currents flowing in lead $j$ are

		\begin{equation}
			\begin{aligned}
				\langle J_c^j\rangle ={}&
				\sum_{j'}\frac{e}{2\pi\hbar}
				\Biggl[4N^j\delta^{jj'}
				-\sum_{\alpha,\beta,m,m'}\!
				\eta_\alpha\eta_\beta\,
				\operatorname{Tr}\!\left[
				\left(S_{mm'}^{\alpha\beta,jj'}(E_F)\right)^\dagger
				S_{mm'}^{\alpha\beta,jj'}(E_F)
				\right]\Biggr]
				(\mu^{j'}-\mu^S).
			\end{aligned}
			\label{eq:charge}
		\end{equation}
		
		\begin{equation}
			\begin{aligned}
				\langle \mathbf{J}_s^j\rangle ={}&
				-\sum_{j',\alpha,\beta}
				\frac{\eta_\alpha\eta_\beta}{4\pi}
				\sum_{m,m'}
				\operatorname{Tr}\!\left[
				\left(S_{mm'}^{\alpha\beta,jj'}(E_F)\right)^\dagger
				\boldsymbol{\sigma}^{\alpha}
				S_{mm'}^{\alpha\beta,jj'}(E_F)
				\right]
				(\mu^{j'}-\mu^S).
			\end{aligned}
			\label{eq:spin}
		\end{equation}
where $2N^j$ is the number of propagating channels in lead $j$, $\eta_e=+1$, $\eta_h=-1$, and the trace is performed over spin. The applied biases \(V^j\) set the electrochemical potentials of the normal leads to \(\mu^j=\mu_{\rm eq}+eV^j\), where $\mu_{\rm eq}$ is the common equilibrium
electrochemical potential, while the superconducting electrochemical potential \(\mu^S\) adjusts to ensure charge-current conservation. The scattering matrix \(S(E_F)\) is evaluated at the Fermi level, corresponding to zero-energy excitation. The derivation of these expressions, including the electron--hole structure of the BdG scattering problem, is given in Appendix~\ref{AppA}. Throughout this work, a voltage bias $V^0=V$ is applied to the right lead, while the left lead is grounded ($V^1=0$), as sketched in Fig.~\ref{Fig1}.
The resulting charge and spin currents are calculated as functions of the chemical potential $\mu$ and expressed in units of $e^2V/h$ and $eV/(4\pi)$, respectively. To implement the tight-binding Hamiltonian of the scattering region, we employ the Kwant package \cite{Groth_2014} as an efficient
numerical framework to define the system geometry and evaluate its scattering matrix.
\section{Equal-spin Andreev reflection and charge spectroscopy}
As sketched in Figs.~\ref{Fig1}(a) and~\ref{Fig1}(b), conventional singlet Andreev reflection couples opposite spins and transfers no net spin through the singlet pair channel, whereas Rashba coupling opens an equal-spin conversion channel~\cite{PhysRevB.101.020502}. The resulting equal-spin correlations are accompanied by an enhanced Edelstein response, whose spectral features closely correlate with those of the anomalous Andreev channel.

We quantify this conversion by the anomalous Andreev fraction
\begin{equation}
\eta=
\frac{R_A^{\mathrm{ES}}}
{R_A^{\mathrm{ES}}+R_A^{\mathrm{OS}}},
\qquad 0\leq\eta\leq1 ,
\label{eq:eta}
\end{equation}
where $R_A^{\mathrm{ES}}$ and $R_A^{\mathrm{OS}}$ denote the total equal-spin and opposite-spin Andreev-reflection probabilities. 
As the chemical potential is swept through the energy spectrum of the confined region, sharp peaks of $\eta$ coincide with a pronounced $y$-polarized spin response [Fig.~\ref{Fig1}(c)] (Edelstein effect). Both signals are sharply confined to selected energy windows, rather than following the overall resonant transmission. This correspondence demonstrates that the superconducting spin response is selectively related to the anomalous equal-spin channel. This distinction is physically important since opposite-spin Andreev conversion transfers Cooper pairs with zero net spin, whereas equal-spin conversion provides a channel for net spin transfer.\\
\begin{figure}[htbp]
	\centering
	\includegraphics[width=0.88\textwidth]{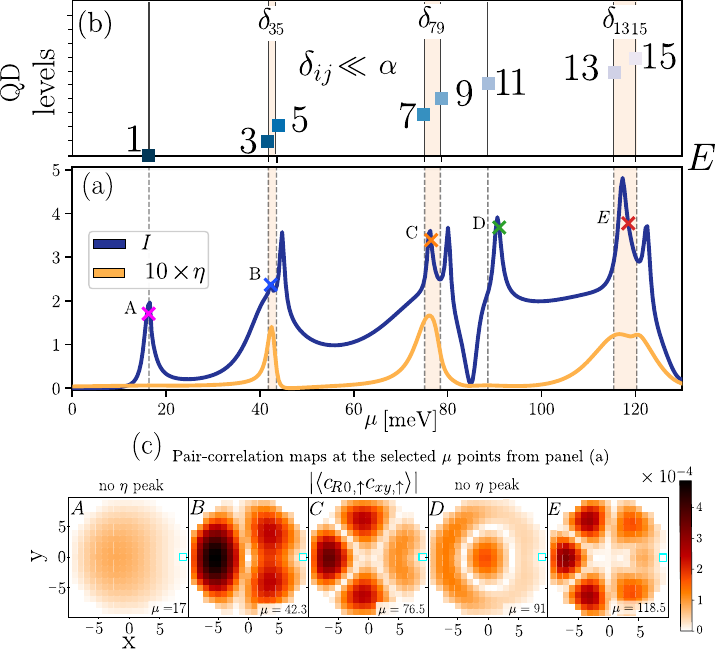}
	\caption{Spectral origin of the anomalous Andreev response. (a) Charge current $I$ (blue) and anomalous Andreev fraction $\eta$ (orange, multiplied by 10) as functions of chemical potential $\mu$. The marked resonances $A$--$E$ identify the spectral windows analyzed in (c). (b) Confined-dot spectrum showing the Rashba-split Kramers doublets and their separations $\delta_{ij}$; the triplet-active windows are associated with small separations relative to the Rashba hopping $\alpha$. (c) Spatial maps of the nonlocal equal-spin pair amplitude $|F_{\uparrow\uparrow}(\mathbf R_0,\mathbf r)|$ at the selected resonances. The extended equal-spin correlations at $B$, $C$, and $E$ coincide with the peaks of $\eta$, whereas they are strongly suppressed at $A$ and $D$. The reference site $\mathbf{R}_0$ is marked in cyan.}
\label{Fig2}
\end{figure}
The corresponding charge signature is shown in Fig.~\ref{Fig2}(a). Each triplet-active energy window, highlighted by orange shading in Fig.~\ref{Fig2}(a), is accompanied by a split charge-current resonance, whose two peaks delimit the chemical potential range in which equal-spin conversion is enhanced. The split resonance provides an experimentally accessible spectral marker of enhanced equal-spin Andreev conversion, associated with nonlocal triplet correlations in the superconducting QD.\\ The microscopic origin of the selectivity is revealed by the isolated normal-dot spectrum in Fig.~\ref{Fig2}(b). In zero magnetic field, the confined levels are Kramers degenerate. In the absence of SOC, additional orbital symmetries produce  higher-degeneracy multiplets; Rashba coupling lifts the orbital degeneracy while preserving time-reversal symmetry. The resulting separation $\delta_{ij}$ between Kramers doublets is small relative to the Rashba hopping $\alpha$ in the triplet-active windows identified in Fig.~\ref{Fig2}. This comparison characterizes the spectral pattern observed here. The detailed normal-state symmetry analysis of the four-site plaquette, the extended square dot and the nearly circular dot is given in Appendix~\ref{AppB}.\\
\begin{figure}[htbp]
	\centering
	\includegraphics[width=0.62\textwidth]{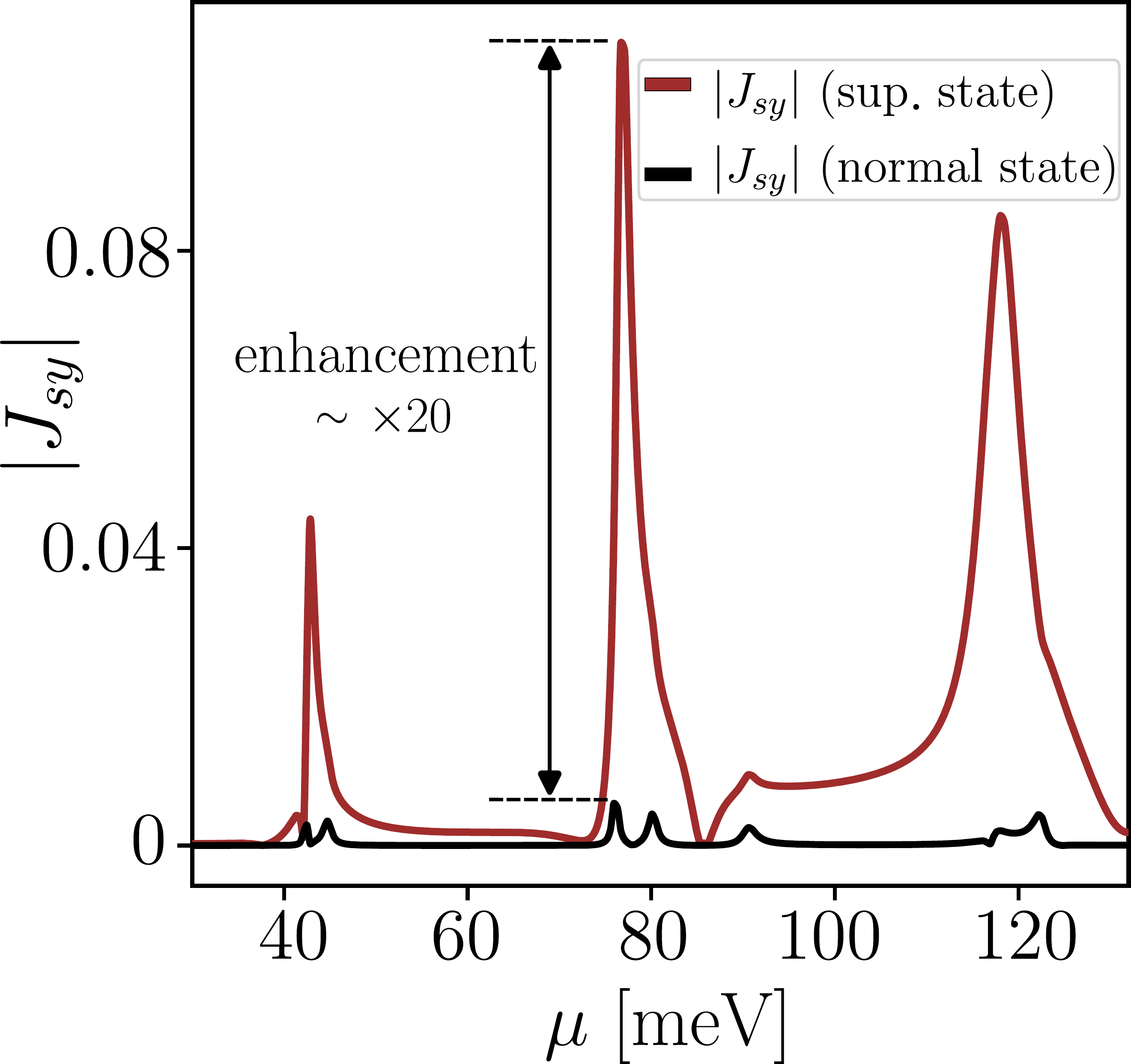}
	\caption{Superconductivity-enhanced Edelstein spin current.
Comparison of the spin-current magnitude $|J_s^y|$ in the normal-state and superconducting systems for identical normal-state parameters. While the normal Rashba system exhibits a weak resonant spin response, superconductivity produces pronounced enhancements at selected spectral windows, reaching approximately a factor of 20.}
	\label{Fig3}
\end{figure}
The triplet character of these resonances is directly visible in real space. Fig.~\ref{Fig2}(c) shows the nonlocal equal-spin correlator
\begin{equation}
F_{\uparrow\uparrow}(\mathbf{R}_0,\mathbf{r})
=
\left\langle
c_{\mathbf{R}_0,\uparrow}c_{\mathbf{r},\uparrow}
\right\rangle ,
\end{equation}
evaluated at the resonances $A$--$E$ of Fig.~\ref{Fig2}(a). At $B$, $C$, and $E$, the resonances with the strongest $\eta$ peaks, 
$|F_{\uparrow\uparrow}|$ spreads across the dot and shows a clear nonlocal structure. At $A$ and $D$, the equal-spin amplitude nearly disappears. The anomalous Andreev peaks thus select the same states that carry the induced triplet correlations.\\
To separate the superconducting contribution from ordinary Rashba charge-to-spin conversion, Fig.~\ref{Fig3} compares $|J_s^y|$ in the superconducting system and in its normal-state counterpart for identical normal-state parameters. The dot in the normal state already displays a finite spin current, as expected for a confined Rashba conductor, but the signal is comparatively weak and follows the ordinary single-particle resonances. Once pairing is switched on, sharp additional structures develop precisely in the triplet-active energy windows where the equal-spin Andreev fraction, and the triplet pair amplitude become large. For the parameters considered here, the maximum spin-current enhancement is approximately a factor of twenty. The triplet-active charge doublet in the QD spectrum therefore is accompanied by an Edelstein current that is not accounted for by the normal Rashba response alone.\\
For the detection, the relevant experimental energy scale is the Rashba-induced splitting $\delta_{ij}$. Thermal broadening of a linear-response resonance is of order $3.5\ k_BT$, so resolving the split peaks requires $3.5\ k_BT\ll\delta_{ij}$~\cite{Ast2016}. For the meV-scale splittings obtained in the confined-dot spectrum, this condition is comfortably satisfied in the superconducting regime of oxide interfaces. LAO/STO devices typically become superconducting at temperatures of order $10^2$~mK~\cite{science.1146006,Gariglio_2009,Reyren}, corresponding to thermal broadening of only a few tens of $\mu$eV. The triplet-active doublets should therefore remain spectroscopically resolved well below $T_c$, while warming through the transition naturally provides the normal-state control measurement.

\section{Conclusion}
Quantum confinement, Rashba SOC, and proximity-induced superconductivity combine to produce a spectrally selective electrical signature of induced triplet correlations. The key signature is a split charge resonance in the current that identifies the gate-voltage windows in which equal-spin conversion is activated. These same resonances exhibit enhanced equal-spin Andreev reflection, nonlocal triplet correlations, and a pronounced superconducting Edelstein response. Their common spectral origin and gate dependence establish charge transport as an experimentally accessible readout of triplet-active superconducting states in confined spin-orbit systems.

\FloatBarrier
\section*{Acknowledgements}
The authors acknowledge support from Horizon Europe EIC Pathfinder under the grant IQARO number 101115190. R.C. and F.R. acknowledge funding from Ministero dell’Istruzione, dell’Università e della Ricerca (MIUR) for the PRIN project STIMO (GrantNo. PRIN 2022TWZ9NR). This work received funds from
the PNRR MUR project PE0000023-NQSTI (TOPQIN and SPUNTO) and from the project INNOVATOR (National centre HPC, big data and quantum computing).

\paragraph{Declaration of interests.}
The authors declare no competing interests.

\begin{appendix}
\numberwithin{equation}{section}
\section{Scattering states, current operators and linear response}
\label{AppA}
We generalize the scattering-matrix approach introduced in Refs.~\cite{Maiellaro2025,SciPostPhysBallistic,PhysRevB.84.024531} to a superconducting scattering region connected to normal-metal leads (where $\Delta=0$). Thus, we define incoming and outgoing scattering operators for each lead, transverse mode, spin projection, and particle-hole sector.

In particular, considering the lead $j$, the second-quantized spinful Nambu field operator is expanded over the propagating transverse modes as
\begin{equation}
		\hat{\Psi}^j(x,y,t)=
		\sum_{m,\sigma,\beta}
		\int_{\mathcal{D}_{jm}}
		\frac{dE}{\sqrt{\hbar |v_m(E)|}}
		e^{-iEt/\hbar}
		\ket{\beta}\otimes\ket{\sigma}
		\times
		\left[
		\chi^{+}_{jm\beta}(x,y)
		\hat{a}^{jm}_{\sigma\beta}(E)
		+
		\chi^{-}_{jm\beta}(x,y)
		\hat{b}^{jm}_{\sigma\beta}(E)
		\right].
	\label{EqSCstate}
\end{equation}
Here, $\beta=e,h$ labels the electron and hole components of the Nambu
spinor, while $\sigma=\uparrow,\downarrow$ denotes the spin projection along
the chosen quantization axis. The operators
$\hat{a}^{jm}_{\sigma\beta}(E)$ and
$\hat{b}^{jm}_{\sigma\beta}(E)$ annihilate, respectively, incoming and
outgoing particles of type $\beta$, spin $\sigma$, energy $E$, and transverse
mode $m$ in lead $j$.

We assume that the longitudinal and transverse motions are separable, so that the mode functions are written as
\begin{equation}
	\chi^{\pm}_{jm\beta}(x,y)
	=
	e^{\pm i\eta_\beta k_m x}\phi_m(y),
\end{equation}
where $\eta_e=+1$ and $\eta_h=-1$. The coordinate $x$ is the longitudinal
coordinate along lead $j$, whereas $y$ is the transverse coordinate. Within
the Andreev approximation, the velocity can be taken as
$v_{j\beta\sigma}(E)\simeq v_m(E)=\hbar k_m(E)/m_e$. The integration domain
$\mathcal{D}_{jm}$ is restricted to the energy interval in which the
transverse mode $m$ is propagating.

The outgoing operators are related to the incoming ones through the full
scattering matrix,
\begin{equation}
	\hat{b}^{jm}_{\sigma\alpha}(E)
	=
	\sum_{j'm'\sigma'\beta}
	S^{\alpha\beta,jj'}_{mm',\sigma\sigma'}(E)
	\hat{a}^{j'm'}_{\sigma'\beta}(E).
	\label{eq:scattering_relation}
\end{equation}
The indices $\alpha,\beta=e,h$ distinguish the particle-hole sectors. Therefore, the same scattering matrix contains both
normal scattering processes, $\alpha=\beta$, and Andreev processes,
$\alpha\neq\beta$.

The incoming operators satisfy the lead average
\begin{equation}
	\begin{split}
		\left\langle
		\hat{a}^{jm\dagger}_{\sigma\beta}(E)
		\hat{a}^{j'm'}_{\sigma'\beta'}(E')
		\right\rangle
		&=
		\delta^{jj'}
		\delta_{mm'}
		\delta_{\sigma\sigma'}
		\delta_{\beta\beta'}
		\delta(E-E')
		f^j_\beta(E),
	\end{split}
	\label{eq:incoming_correlator}
\end{equation}
where $f^j_\beta(E)$ is the Fermi distribution function of particles of type
$\beta$ and lead $j$.

The charge and spin currents are obtained by evaluating the expectation value
of the corresponding current-density operator in lead $j$. In compact form,
we write
\begin{equation}
	\left\langle J_\nu^j \right\rangle
	=
	\frac{i\hbar}{2m_e}
	\left[
	\left\langle
	\partial_x \Psi^{j\dagger}
	\Sigma_\nu
	\Psi^j
	\right\rangle
	-
	\left\langle
	\Psi^{j\dagger}
	\Sigma_\nu
	\partial_x \Psi^j
	\right\rangle
	\right],
	\label{meanvalue1}
\end{equation}
where
\begin{equation}
	\Sigma_\nu
	=
	\sum_{\beta}
	\eta_\beta
	P_{\beta\beta}\otimes s^\nu_\beta .
\end{equation}
Here, $P_{\beta\beta}$ projects onto the particle-hole sector $\beta$. 
For the charge current, $s^c_\beta=-e\,\mathbb{I}_{sp}$, with 
$\mathbb{I}_{sp}$ denoting the $2\times2$ identity matrix in spin space. 
For the spin current, $s^{s_i}_\beta=(\hbar/2)\sigma^i_\beta$, where 
$\vec{\sigma}_e=\vec{\sigma}$ and $\vec{\sigma}_h=\vec{\sigma}^{*}$, with $\vec{\sigma}$ the Pauli matrix vector.

Substituting Eq.~\eqref{EqSCstate} into Eq.~\eqref{meanvalue1}, and using
the scattering relation in Eq.~\eqref{eq:scattering_relation}, one obtains
the charge and spin currents in terms of the scattering amplitudes:	
\begin{equation}
\langle J_c^j\rangle={}-
\frac{e}{h}\sum_{j'\alpha\beta}
\eta_\alpha\int dE\,
\Biggl[2\mathcal N^j\delta^{jj'}\delta_{\alpha\beta}-\sum_{mm'}\operatorname{Tr}\Bigl[
\bigl(S_{mm'}^{\alpha\beta,jj'}(E)\bigr)^\dagger
S_{mm'}^{\alpha\beta,jj'}(E)\Bigr]
\Biggr]f^{j'}_\beta(E).
\label{chargecur}
\end{equation}
\begin{equation}
\langle \vec J_s^j\rangle={}-\frac{1}{4\pi}\sum_{j'\alpha\beta}
\eta_\alpha\int dE\sum_{mm'}\operatorname{Tr}\Bigl[
\bigl(S_{mm'}^{\alpha\beta,jj'}(E)\bigr)^\dagger \vec\sigma^\alpha
S_{mm'}^{\alpha\beta,jj'}(E)\Bigr]
 f^{j'}_\beta(E).
\label{spincur}
\end{equation}

The trace is performed over the spin indices. These expressions show that the current in a normal lead receives contributions from all scattering processes allowed by the superconducting region, including electron-hole conversion by Andreev reflection.

At equilibrium, all the normal reservoirs and the superconducting region share
the same electrochemical potential $\mu_{\rm eq}$. When external voltages are applied, the
electrochemical potential of lead $j$ is shifted as
\begin{equation}
	\mu^j=\mu_{\rm eq}+eV^j .
\end{equation}
In the superconducting scattering problem, however, the occupation factors of
electron and hole states injected from the leads have to be measured with
respect to the chemical potential of the superconducting region, $\mu^S$.
Following Refs.~\cite{PhysRevB.53.16390,Kummel1985}, we write
\begin{equation}
	f^j_\beta(E)
	=
	\left[
	1+
	\exp
	\left(
	\frac{E-\eta_\beta(\mu^j-\mu^S)}{k_B T}
	\right)
	\right]^{-1}.
	\label{eq:fermi_sc}
\end{equation}
Thus, the relevant driving quantity is the difference
$\mu^j-\mu^S$, rather than the absolute shift of the normal reservoirs.

Assuming $\mu^j-\mu^S$ to be small, we expand the current expressions to first order in the external driving voltages. Within linear-response theory, at zero temperature, the charge and spin currents become
\begin{equation}
\langle J_c^j\rangle=\sum_{j'}\frac{e}{2\pi\hbar}\Biggl[
4N^j\delta^{jj'}-\sum_{\substack{\alpha,\beta\\m,m'}}\eta_\alpha\eta_\beta
\operatorname{Tr}\Bigl[
\bigl(S_{mm'}^{\alpha\beta,jj'}(E_F)\bigr)^\dagger
S_{mm'}^{\alpha\beta,jj'}(E_F)\Bigr]
\Biggr](\mu^{j'}-\mu^S).
\label{charge_current2}
\end{equation}
\begin{equation}
\langle \vec J_s^j\rangle=
-\sum_{j'\alpha\beta}\frac{\eta_\alpha\eta_\beta}{4\pi}
\sum_{mm'}\operatorname{Tr}\Bigl[
\bigl(S_{mm'}^{\alpha\beta,jj'}(E_F)\bigr)^\dagger\vec\sigma^\alpha
S_{mm'}^{\alpha\beta,jj'}(E_F)\Bigr](\mu^{j'}-\mu^S).
\label{spin_current2}
\end{equation}
After applying an external voltage bias, the superconducting chemical potential 
$\mu^S$ is determined self-consistently from charge-current conservation, 
$\sum_j \langle J_c^j(V,\mu^S(V))\rangle=0$. By writing the linear-response 
charge current as $\langle J_c^j\rangle=\sum_{j'}G^c_{jj'}(\mu^{j'}-\mu^S)$, 
where $G^c_{jj'}$ is the charge-response matrix defined by Eq.~\eqref{charge_current2}, 
this condition gives
\begin{equation}
	\mu^S
	=
	\frac{
		\sum_{j,j'}G^c_{jj'}\mu^{j'}
	}{
		\sum_{j,j'}G^c_{jj'}
	}.
	\label{mus}
\end{equation}
Thus, $\mu^S$ is generally a weighted average of the normal-lead 
electrochemical potentials. In a symmetric two-terminal configuration with 
symmetric bias, $\mu^0=\mu_{\rm eq}+eV/2$ and $\mu^1=\mu_{\rm eq}-eV/2$, Eq.~\eqref{mus} reduces 
to $\mu^S=\mu_{eq}$.

\FloatBarrier
\numberwithin{figure}{section}
\section{Confined-dot spectral symmetry in the normal state}
\label{AppB}
To elucidate the normal-state spectral structure discussed in the main text, we analyze the rotational symmetry of a four-site plaquette and then extend the argument to larger dots.

\begin{figure}[htbp]
	\centering
	\includegraphics[width=1.0\textwidth]{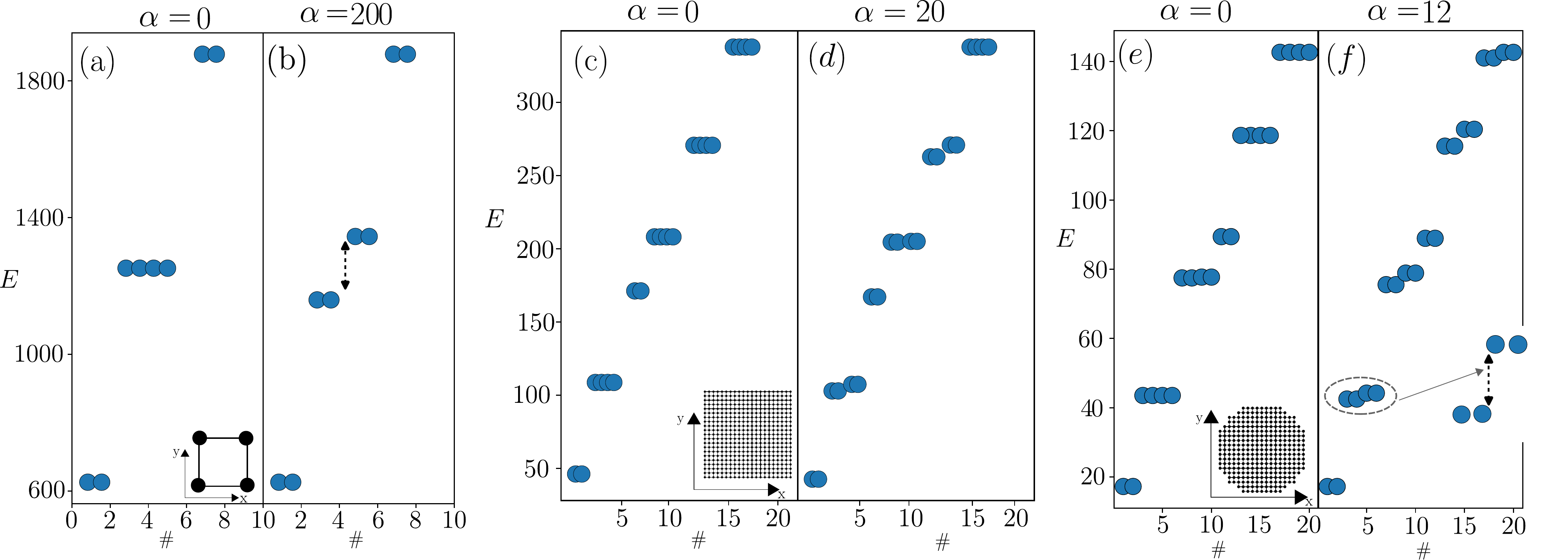}
	\caption{Symmetry-controlled evolution of the quantum-dot spectrum.
		Energy spectra for the four-site square plaquette [(a),(b)], extended square dot
		[(c),(d)], and nearly circular dot [(e),(f)], shown for the corresponding
		geometries in the insets. The left panels [(a),(c),(e)] show the spectra without
		spin-orbit coupling ($\alpha=0$), where the spatial symmetries of the confined
		systems produce the characteristic orbital degeneracies. The right panels
		[(b),(d),(f)] show the corresponding spectra with Rashba coupling. Spin-orbit
		coupling lifts the orbital degeneracy while preserving time-reversal symmetry,
		splitting each quartet into two Kramers doublets. The relevant conserved
		symmetry is the combined spin-orbital rotation $\tilde{R}_4$. All energies and Rashba coupling strengths are expressed in meV.}
	\label{Spettro}
\end{figure}
\subsection{Four-site plaquette and orbital degeneracies}

We consider a four-site square plaquette with counterclockwise site labels $1,2,3,4$ (sites $1,2$ on the lower edge and $4,3$ on the upper edge). The hopping amplitudes along the horizontal and vertical bonds are denoted by $t_x$ and $t_y$, respectively. We use the spinful basis $(1\uparrow,1\downarrow,\ldots,4\uparrow,4\downarrow)$. In the absence of spin-orbit coupling (SOC) and magnetic fields, the Hamiltonian factorizes into orbital and spin sectors,
\begin{equation}
	H_0=H_{\rm orb}\otimes\mathbb I_2.
\end{equation}
For equal hopping amplitudes $t_x=t_y=t$, the orbital Hamiltonian can be written in terms of the $90^\circ$ rotation $R_4$,
\begin{equation}
	\begin{gathered}
		H_{\rm orb}=\varepsilon_0\mathbb I_4-t(R_4+R_4^\dagger),\\
		R_4=\begin{pmatrix}0&0&0&1\\1&0&0&0\\0&1&0&0\\0&0&1&0\end{pmatrix},
	\end{gathered}
\end{equation}
Here, $\varepsilon_0$ denotes the on-site energy. Since $[H_{\rm orb},R_4]=0$, the orbital eigenstates can be labelled by the eigenvalues $r=1,\pm i,-1$ of $R_4$. Their energies follow directly from
\begin{equation}
	\begin{aligned}
		E(r)&=\varepsilon_0-t(r+r^*),\\
		E(1)&=\varepsilon_0-2t,\qquad E(\pm i)=\varepsilon_0,\\
		E(-1)&=\varepsilon_0+2t.
	\end{aligned}
\end{equation}
Including the two spin projections, this gives the $2$--$4$--$2$ spectral structure: the central quartet is formed by the complex-conjugate orbital states $r=\pm i$ and their spin partners. The states $r=\pm1$ instead produce the outer spin doublets. For completeness, the orbital partners of the central quartet can be chosen as
\begin{equation}
	\begin{aligned}
		|+i\rangle&=\tfrac12(1,-i,-1,i)^T,\\
		|-i\rangle&=\tfrac12(1,i,-1,-i)^T.
	\end{aligned}
\end{equation}
They are mapped into one another by complex conjugation, which preserves the energy of the real spin-independent orbital Hamiltonian. Their common eigenenergy is therefore fixed at $\varepsilon_0$, before counting spin. In this way the $2$--$4$--$2$ spectrum follows from the orbital rotation and the absence of magnetic fields, without diagonalizing a general $8\times8$ spinful matrix.

If $t_x\ne t_y$, the $C_4$ rotational symmetry is broken and the central quartet generally resolves into two spin-degenerate doublets even without SOC. The remaining $180^\circ$ rotation does not protect the fourfold degeneracy. More explicitly, writing $R_4^{\rm orb}=R_4\otimes\mathbb I_2$, the anisotropic case satisfies
\begin{equation}
	[H_0,R_4^{\rm orb}]\ne0,\qquad
	[H_0,(R_4^{\rm orb})^2]=0.
\end{equation}
The residual symmetry classifies states by their parity under a half-turn, but does not equate the energies of the two orbital partners. This distinguishes splitting produced by broken spatial symmetry from Rashba-induced splitting in an otherwise $C_4$-symmetric dot.

\subsection{Rashba coupling and combined spin--orbital rotation}

We now include Rashba SOC~\cite{PhysRevLett.89.276803}. Spin-dependent hopping breaks orbital rotation symmetry by itself, $[H,R_4\otimes\mathbb I_2]\ne0$, but preserves the combined spin--orbital rotation
\begin{equation}
	\widetilde R_4=R_4\otimes e^{-i\pi\sigma_z/4},
	\qquad [H,\widetilde R_4]=0.
\end{equation}
The product states $|r,\uparrow\rangle$ and $|r,\downarrow\rangle$ have combined-rotation eigenvalues $r e^{-i\pi/4}$ and $r e^{+i\pi/4}$, respectively. Each invariant sector contains two states that can hybridize. The four sectors, grouped into time-reversed pairs, are
\begin{equation}
	\begin{aligned}
		e^{-i\pi/4}:\;&\{|1,\uparrow\rangle,|-i,\downarrow\rangle\},\\
		e^{+i\pi/4}:\;&\{|1,\downarrow\rangle,|+i,\uparrow\rangle\},\\
		e^{+3i\pi/4}:\;&\{|+i,\downarrow\rangle,|-1,\uparrow\rangle\},\\
		e^{-3i\pi/4}:\;&\{|-i,\uparrow\rangle,|-1,\downarrow\rangle\}.
	\end{aligned}
\end{equation}
In particular, SOC does not directly couple the two central orbital states $r=\pm i$ to one another; it hybridizes them with the bonding or antibonding states in the corresponding spin--orbital sectors. The two first sectors form one time-reversed pair, and the last two form the other. Because the full Hamiltonian is invariant under time reversal and the spin is half-integer, no level can lose its twofold Kramers degeneracy unless time-reversal symmetry is broken. What Rashba SOC removes is the extra orbital degeneracy between the two Kramers pairs. The combined operation $\widetilde R_4$ makes this distinction explicit: the spin and orbital labels separately cease to be conserved, whereas their combined-rotation eigenvalue remains a good quantum number.

\subsection{Exact splitting of the central quartet}

Writing $\alpha$ for the Rashba hopping, the symmetry sectors reduce the spinful plaquette Hamiltonian to two distinct $2\times2$ blocks, each occurring twice:
\begin{equation}
	\begin{aligned}
		B_{\rm low}&=\begin{pmatrix}
			\varepsilon_0-2t&\sqrt2\alpha\\
			\sqrt2\alpha&\varepsilon_0
		\end{pmatrix},\\[3pt]
		B_{\rm high}&=\begin{pmatrix}
			\varepsilon_0&\sqrt2\alpha\\
			\sqrt2\alpha&\varepsilon_0+2t
		\end{pmatrix}.
	\end{aligned}
\end{equation}
Diagonalizing these matrices yields four Kramers doublets at energies $\varepsilon_0\pm A$ and $\varepsilon_0\pm B$, where
\begin{equation}
	\begin{aligned}
		A&=t+\sqrt{t^2+2\alpha^2},\\
		B&=\sqrt{t^2+2\alpha^2}-t.
	\end{aligned}
\end{equation}
Equivalently, the four distinct energy values can be listed as
\begin{equation}
	\begin{aligned}
		E_1&=\varepsilon_0-t-\sqrt{t^2+2\alpha^2},\\
		E_2&=\varepsilon_0+t-\sqrt{t^2+2\alpha^2},\\
		E_3&=\varepsilon_0-t+\sqrt{t^2+2\alpha^2},\\
		E_4&=\varepsilon_0+t+\sqrt{t^2+2\alpha^2}.
	\end{aligned}
\end{equation}
Each value is twofold degenerate by Kramers symmetry. At $\alpha=0$, $A=2t$ and $B=0$, recovering the original $2$--$4$--$2$ structure. The central quartet splits into two doublets at $\varepsilon_0\pm B$, separated by
\begin{equation}
	\delta_{\rm SO}=2B
	=2\!\left(\sqrt{t^2+2\alpha^2}-t\right)
	\simeq\frac{2\alpha^2}{t}\quad(\alpha\ll t).
\end{equation}
The quadratic small-SOC splitting allows the doublets to remain close in energy even at finite Rashba coupling. A useful condition for their spectral overlap is $\delta_{\rm SO}\lesssim \alpha$. When this condition is fulfilled, the two Kramers doublets remain spectrally overlapping and can jointly participate in the Andreev process.
\subsection{Extension to the larger square and nearly circular dots}

For a rectangular lattice of $N_x\times N_y$ sites with open boundaries, separation of variables gives the normal-state energies
\begin{equation}
	\begin{aligned}
		E_{n_x,n_y}=\varepsilon_0
		&-2t_x\cos\!\frac{n_x\pi}{N_x+1}-2t_y\cos\!\frac{n_y\pi}{N_y+1},
	\end{aligned}
\end{equation}
with $n_\ell=1,\ldots,N_\ell$. These energies follow from the separable open-boundary eigenfunctions
\begin{equation}
	\begin{aligned}
		\psi_{n_x,n_y}(j_x,j_y)
		={}\frac{2}{\sqrt{(N_x+1)(N_y+1)}}\sin\!\frac{n_x\pi j_x}{N_x+1}
		\sin\!\frac{n_y\pi j_y}{N_y+1}.
	\end{aligned}
\end{equation}
Here $j_x=1,\ldots,N_x$ and $j_y=1,\ldots,N_y$ label lattice coordinates. In the square case ($N_x=N_y$ and $t_x=t_y$), $E_{n_x,n_y}=E_{n_y,n_x}$. For $n_x\ne n_y$, the two distinct orbital states $|n_x,n_y\rangle$ and $|n_y,n_x\rangle$ therefore form a degenerate pair; together with spin they produce a quartet. The underlying orbital rotation maps lattice coordinates according to $(j_x,j_y)\mapsto(N+1-j_y,j_x)$. Applying this mapping to the separable eigenfunctions shows that the two states are exchanged, consistent with the action of the $90^\circ$ orbital rotation,
\begin{equation}
	R_4|n_x,n_y\rangle
	=(-1)^{n_y+1}|n_y,n_x\rangle,
\end{equation}
up to a phase convention. With SOC, the conserved operation is again $\widetilde R_4=R_4\otimes e^{-i\pi\sigma_z/4}$. The orbital quartets generally resolve into pairs of Kramers doublets, with splittings determined by the corresponding SOC matrix elements and surrounding energy levels.

Figure~\ref{Spettro} compares the four-site plaquette [panels (a),(b)], a larger square dot [(c),(d)], and the nearly circular lattice dot used in the transport calculations in this work [(e),(f)]. The latter has a discretized boundary that preserves the lattice $C_4$ symmetry for the geometry studied. All three systems exhibit the same qualitative progression from orbital quartets to Rashba-split Kramers doublets. The actual splittings depend on the dot geometry and are not given universally by the four-site expression above. In particular, the square-lattice discretization preserves the relevant discrete rotation, even though the occupied sites need not form a perfect geometric square. The three panels therefore test a symmetry principle rather than an identical numerical level-spacing formula.

\FloatBarrier
\end{appendix}
\bibliography{Bib2_npj}
\end{document}